\documentclass[twocolumn,pra,aps,showpacs,superscriptaddress,floatfix,showkeys,nofootinbib,10pt]{revtex4-2}

\usepackage[T1]{fontenc}
\usepackage{amsmath,amsfonts,amssymb,amsthm}
\usepackage{dsfont}
\usepackage[toc,page]{appendix}
\usepackage{bbm}
\usepackage{enumitem}
\usepackage{framed}
\usepackage[caption=false]{subfig}
\usepackage{tabularx}
\usepackage{graphicx}
\usepackage{siunitx}
\usepackage{hyperref}
\usepackage{tikz}
\usetikzlibrary{arrows.meta}

\newcounter{rowcntr}[table]
\renewcommand{\therowcntr}{\thetable.(\alph{rowcntr})}

\newcolumntype{N}{>{\refstepcounter{rowcntr}\therowcntr}c}

\AtBeginEnvironment{tabular}{\setcounter{rowcntr}{0}}

\newcommand{\be}{\begin{equation}} \newcommand{\ee}{\end{equation}}
\newcommand{\ba}{\begin{aligned}} \newcommand{\ea}{\end{aligned}}

\DeclareRobustCommand\openone{\leavevmode\hbox{\small1\normalsize\kern-.33em1}}%

\begin{document}

\title{Concurrence and nonlocality relation for different Bell inequalities}

\author{Robert Okula} \email{rbrt.okula@gmail.com}
\affiliation{Department of Algorithms and System Modeling, Faculty of Electronics, Telecommunications and Informatics, Gda\'{n}sk University of Technology, Poland}
\affiliation{Department of Physics, Stockholm University, 106 91 Stockholm, Sweden}
\author{Piotr Mironowicz} 
\affiliation{Department of Algorithms and System Modeling, Faculty of Electronics, Telecommunications and Informatics, Gda\'{n}sk University of Technology, Poland}
\affiliation{International Centre for Theory of Quantum Technologies, University of Gdańsk, Jana Bażyńskiego 1A, 80-309 Gdańsk, Poland}

\date{\today}

\begin{abstract}
We investigate the relation between concurrence and Bell nonlocality in two-qubit systems. For each of six Bell inequalities, we numerically minimize the concurrence over two-qubit states and local projective measurements at prescribed values of the Bell expression. We compare the estimates using two measures of violation, the fraction of the quantum bound attained and the normalized excess above the local bound.
\end{abstract}


\maketitle

\section{Introduction}
Quantum entanglement can be quantified using a variety of inequivalent measures, each capturing different aspects of the nonclassical properties of composite quantum systems~\cite{Horodecki2009}. Among the most widely studied measures are the entanglement of formation, defined as the minimum average entanglement entropy over all pure-state decompositions of a given state, and the negativity, determined by the negative eigenvalues of its partial transpose~\cite{Vidal2002}. More generally, the characterization of quantum correlations extends beyond the framework of entanglement, encompassing concepts such as quantum discord and Bell nonlocality.

Although closely related, these notions are fundamentally distinct. In particular, quantum discord can persist in separable states~\cite{Ollivier2001}, whereas certain entangled mixed states admit a local hidden-variable description for all local projective measurements~\cite{Werner1989}. These distinctions motivate a systematic investigation of the quantitative relationships between different measures of entanglement and the magnitude of Bell inequality violations.

For two qubits, concurrence $C$ is particularly well suited to numerical studies of mixed states. In \cite{Hill1997}, the authors showed that the entanglement of formation is a monotonically increasing function of $C$ for states of rank at most two. Later, this result was extended \cite{Wootters1998} to arbitrary two-qubit states and derived a closed expression for $C$ in terms of the density operator. This expression allows one to evaluate the convex roof underlying concurrence~\cite{Hildebrand2007} without optimizing over pure-state decompositions.

There are practical ways to utilize concurrence in several quantum phenomena. For example, in quantum spin chains, concurrence has been used to quantify how temperature and external magnetic fields affect pairwise entanglement~\cite{Arnesen2001} and to investigate critical scaling near quantum phase transitions~\cite{Osterloh2002}. Its time dependence has been used to compare entanglement dynamics in regular and chaotic regimes of the quantum kicked top~\cite{Fulop2023} and to identify the finite-time loss of entanglement between two atoms undergoing spontaneous emission~\cite{Yu2004}. In quantum communication, concurrence quantifies the entanglement that can be distributed through an unmodulated spin chain~\cite{Bose2003}. For three qubits, the monogamy inequality for squared concurrence constrains how strongly one qubit can be entangled with each of the other two~\cite{Coffman2000}. In photonic experiments, the concurrence of a pure two-qubit state has also been measured directly using two copies of the state~\cite{Walborn2006}.

When the density operator is unknown, the bounds that can be placed on a physical quantity depend on the information available about the system. For example, a known Lindblad generator can be used to constrain reduced density operators and thereby bound steady-state expectation values~\cite{FriasPerez2026}. Entanglement can be certified and the negativity lower-bounded directly from the observed correlations, without specifying the measurements or the local Hilbert-space dimensions~\cite{Moroder2013}. Such certification is device-independent. In this framework, the devices are treated as black boxes, and the certification relies solely on the observed input-output statistics, without requiring a model of their internal workings~\cite{Brunner2014}. By contrast, bounds on two-qubit concurrence obtained by fixing the local dimensions while leaving the measurements uncharacterized are semi-device-independent~\cite{Liang2011}.

In a Bell experiment, a referee distributes a bipartite state (e.g., polarization-entangled photons) to two spatially separated observers, Alice and Bob, who randomly select local observables from sets $\{M_x^{A}\}$ and $\{M_y^{B}\}$, respectively.  For binary projective measurements, the local observables can be expressed as $M_z^{P} = \Pi_{+,z}^{P} - \Pi_{-,z}^{P} = 2\Pi_{+,z}^{P} - \openone^{P},$ where $P \in \{A,B\}$ denotes the respective subsystem and $z$ labels the local measurement setting. The CHSH expression~\cite{CHSH1969} equals
\begin{equation} \label{eq:chsh}
    \mathfrak{B} = \langle E(0,0) \rangle + \langle E(0,1) \rangle + \langle E(1,0) \rangle - \langle E(1,1) \rangle,
\end{equation}
where the correlation operator is
\begin{equation} \label{eq:correlator}
\begin{split}
    E(x,y) &= M_x^{A} \otimes M_y^{B} \\
    &= \left(2\Pi_{+,x}^{A} - \openone^{A}\right)
       \otimes \left(2\Pi_{+,y}^{B} - \openone^{B}\right) \\
    &= 4 \Pi_{+,x}^{A} \otimes \Pi_{+,y}^{B}
       - 2 \Pi_{+,x}^{A} \otimes \openone^{B} \\
    &\quad - 2 \openone^{A} \otimes \Pi_{+,y}^{B}
       + \openone^{A} \otimes \openone^{B}.
\end{split}
\end{equation}

Under \textit{local realism}, physical properties exist independently of observation, and local measurement choices cannot influence distant outcomes, imposing the classical bound $|\mathfrak{B}_{\mathrm{CHSH}}|_{\mathcal{L}} = 2$. Quantum correlations can exceed this bound. Although individual correlators can reach unity in magnitude, quantum operator constraints preclude simultaneous maximization of all four signed CHSH terms. At maximal violation, each correlator has magnitude $1/\sqrt{2}$, yielding \textit{Tsirelson's bound}~\cite{cirelson_quantum_1980}, $|\mathfrak{B}_{\mathrm{CHSH}}|_{\mathcal{Q}} = 2\sqrt{2}$, attainable with maximally entangled states.

Beyond CHSH, numerous Bell inequalities~\cite{PhysRevLett.61.662, PhysRevA.87.020302, PhysRevLett.129.150403, PhysRevA.78.032112} have been developed to characterize partial separability~\cite{Gisin_1998, Seevinck_2002, PhysRevLett.88.230406} or optimize noise resistance using Frank--Wolfe algorithms~\cite{Designolle_2023, PhysRevA.96.012113, brierley2017convexseparationconvexoptimization}. While any Bell violation certifies entanglement, its magnitude raises a more quantitative question on the minimum entanglement compatible with a given violation.

The CHSH inequality provides an analytical benchmark for this problem. Denoting the absolute CHSH value by $S=|\mathfrak{B}_{\mathrm{CHSH}}|$, its maximum for a two-qubit state $\rho$ is bounded by the concurrence $C(\rho)$~\cite{Verstraete2002} as
\begin{equation}
    S_{\max}(\rho) \leq 2\sqrt{1+C(\rho)^2}.
\end{equation}
Pure states saturate this bound for every $C\in[0,1]$. Consequently, the minimum concurrence compatible with $2<S\leq 2\sqrt{2}$ is~\cite{Verstraete2002,Zhu2024}
\begin{equation}
    C_{\min}(S) = \sqrt{S^2/4-1}.
\end{equation}
Bounds on concurrence have also been derived for families of CH and asymmetric CHSH inequalities~\cite{Liang2011,Zhu2024}.

The analytical dependence obtained for CHSH motivates a systematic investigation of how the minimum concurrence scales with the violation of other Bell inequalities. A related problem was addressed in \cite{Okula2026}, where quantum discord was numerically minimized at fixed values of six Bell expressions. Here, we investigate the corresponding problem for concurrence. For each Bell expression, we estimate the minimum concurrence compatible with a prescribed violation by jointly optimizing over all two-qubit density operators and local measurement settings. We compare the resulting curves across the full range of violations attainable with two qubits, emphasizing their scaling near the local bound.

<tutaj skład publikacji>

\subsection{Concurrence definition}
Let us consider a bipartite quantum system $\rho^{AB}$ composed of two subsystems $\rho^A$ and $\rho^B$, each characterized by a Hilbert space of dimension $d$. While quantum discord encompasses a broader spectrum of nonclassical correlations, concurrence specifically quantifies the degree of quantum entanglement between the constituent subsystems. For a pure bipartite state $\rho^{AB} = |\psi^{AB}\rangle\langle\psi^{AB}|$, concurrence is defined as:
\begin{equation} \label{eq:concurrence_pure}
    C(|\psi^{AB}\rangle) = \sqrt{2\left(1-\operatorname{Tr}\left[(\rho^A)^2\right]\right)},
\end{equation}
where $\rho^A = \operatorname{Tr}_B(\rho^{AB})$ represents the reduced density matrix of subsystem $A$, obtained by performing the partial trace over subsystem $B$. Since the reduced density matrices of a pure bipartite state share the same nonzero eigenvalues, an equivalent expression can be obtained by considering subsystem $B$.

The above formulation establishes a direct relationship between quantum entanglement and the purity of the reduced density matrix. For a separable pure state, each subsystem remains in a pure state, yielding $\operatorname{Tr}[(\rho^A)^2] = 1$ and, consequently, zero concurrence. Conversely, for a maximally entangled state, the reduced density matrix becomes maximally mixed, i.e., $\rho^A = \mathbb{I}_d/d$, resulting in the maximum attainable concurrence:
\begin{equation} \label{eq:concurrence_max}
    C_{\mathrm{max}} = \sqrt{\frac{2(d-1)}{d}}.
\end{equation}
Accordingly, concurrence ranges from $0$ to $1$ for two-qubit systems ($d=2$) and from $0$ to $2/\sqrt{3}$ for two-qutrit systems ($d=3$) \cite{Rungta2003}.

For mixed quantum states, the loss of purity of the constituent subsystems may also originate from statistical mixing. Consequently, the above definition is generalized through the convex roof construction \cite{Uhlmann2000,Rungta2003}. Considering all possible pure-state decompositions of the density matrix:
\begin{equation}
    \rho^{AB} = \sum_i p_i |\psi_i^{AB}\rangle\langle\psi_i^{AB}|,
\end{equation}
where $p_i \geq 0$ and $\sum_i p_i = 1$, concurrence is defined as the minimum average concurrence over all such decompositions:
\begin{equation} \label{eq:concurrence}
    C(\rho^{AB}) = \min_{\{p_i,|\psi_i^{AB}\rangle\}}
    \sum_i p_i C(|\psi_i^{AB}\rangle).
\end{equation}

In the particular case of two-qubit systems, the above optimization admits an analytical solution \cite{Wootters1998}. Introducing the spin-flipped density matrix:
\begin{equation}
    \widetilde{\rho}^{AB} = (\sigma_y \otimes \sigma_y)
    (\rho^{AB})^{*}(\sigma_y \otimes \sigma_y),
\end{equation}
where $\sigma_y$ denotes the Pauli-$Y$ matrix and the asterisk represents complex conjugation in the computational basis; concurrence can be expressed as:
\begin{equation} \label{eq:concurrence_qubit}
    C(\rho^{AB}) = \max\{0,\lambda_1-\lambda_2-\lambda_3-\lambda_4\},
\end{equation}
where $\lambda_i$ are the square roots of the eigenvalues of the matrix product $\rho^{AB}\widetilde{\rho}^{AB}$, arranged in descending order.

For two-qutrit systems, a general closed-form analytical expression analogous to \eqref{eq:concurrence_qubit} is unavailable. Consequently, the evaluation of concurrence for arbitrary mixed two-qutrit states generally requires numerical optimization of \eqref{eq:concurrence} or the application of appropriate analytical bounds.

\section{Characterization of two-qubit entanglement}
\label{sec:concurrencemethod}\label{sec:discordmethod}

Alice and Bob share a two-qubit state $\rho$. We quantify its entanglement
by the concurrence and study how this quantity varies under constraints
on the violation of Bell inequalities. We construct $\rho$ directly from
its spectral decomposition, following the parametrization of Kong and
Ting~\cite{kong2022mixedstateparametrizationtwoqubit}.

\subsection{Parametrization of the two-qubit state}
\label{ss:twoqubitstate}

We order the state parameters in the optimization vector $X\in\mathbb{R}^{N_D}$ as follows.
\begin{equation}
\begin{aligned}
(X_0,\ldots,X_6) &= (\mu_0,\mu_1,\mu_2,\theta,\psi,\theta',\psi'),\\
(X_7,\ldots,X_{14}) &= (\theta_0,\psi_0,\theta_{21},\psi_{21},
                         \theta_{32},\psi_{32},\chi,\zeta).
\end{aligned}
\label{eq:state_parameters}
\end{equation}
The first three entries determine the spectral weights. The remaining
twelve angles, taken in $[0,2\pi)$, determine an orthonormal basis. Different parameter vectors can represent the same state.

For each pair of angles $(t,p)$, we define
\begin{equation}
 c(t,p)=\cos(t/2)e^{-ip/2},\qquad
 s(t,p)=\sin(t/2)e^{ip/2}.
 \label{eq:mixing_params}
\end{equation}
We write $(c,s)$ and $(c',s')$ for the coefficients evaluated at
$(\theta,\psi)$ and $(\theta',\psi')$, respectively, and $(c_j,s_j)$
for those evaluated at $(\theta_j,\psi_j)$ with $j\in\{0,21,32\}$.
An overbar denotes complex conjugation. The local bases are
\begin{equation}
\begin{aligned}
 |\phi\rangle &= c|0\rangle+s|1\rangle, &
 |\phi_\perp\rangle &=-\bar{s}|0\rangle+\bar{c}|1\rangle,\\
 |\phi'\rangle &= c'|0\rangle+s'|1\rangle, &
 |\phi'_\perp\rangle &=-\overline{s'}|0\rangle+\overline{c'}|1\rangle .
\end{aligned}
\end{equation}
Their tensor products form the ordered basis
\begin{equation}
\begin{aligned}
 |d_0\rangle &=|\phi\rangle\otimes|\phi'\rangle, &
 |d_1\rangle &=|\phi_\perp\rangle\otimes|\phi'_\perp\rangle,\\
 |d_2\rangle &=|\phi\rangle\otimes|\phi'_\perp\rangle, &
 |d_3\rangle &=|\phi_\perp\rangle\otimes|\phi'\rangle .
\end{aligned}
\label{eq:basis}
\end{equation}

We set
\begin{equation}
 q_+=\sin\chi,\qquad q_-=\cos\chi
 \label{eq:entanglement_params}
\end{equation}
and express the successive rotations in terms of three auxiliary vectors
\begin{align*}
 |\Psi_\perp\rangle &=-e^{i\zeta}q_-|d_0\rangle+q_+|d_1\rangle,\\
 |a\rangle &=c_{32}|d_2\rangle+s_{32}|d_3\rangle,\qquad
 |b\rangle =-\bar{s}_{32}|d_2\rangle+\bar{c}_{32}|d_3\rangle .
\end{align*}
The four orthonormal vectors entering the spectral decomposition are then
\begin{equation}\label{eq:explicit_param}
\begin{aligned}
 |e_0\rangle &=q_+|d_0\rangle+e^{-i\zeta}q_-|d_1\rangle,\\
 |e_1\rangle &=c_{21}|\Psi_\perp\rangle+s_{21}|a\rangle,\\
 |e_2\rangle &=-c_0\bar{s}_{21}|\Psi_\perp\rangle
                +c_0\bar{c}_{21}|a\rangle+s_0|b\rangle,\\
 |e_3\rangle &=\bar{s}_0\bar{s}_{21}|\Psi_\perp\rangle
                -\bar{s}_0\bar{c}_{21}|a\rangle+\bar{c}_0|b\rangle .
\end{aligned}
\end{equation}
The angle $\chi$ fixes the entanglement of $|e_0\rangle$. The concurrence
of the mixed state generally depends on all four projectors and their weights.

We obtain the fourth weight from the first three and form the unnormalized matrix
\begin{equation}
 \mu_3=1-(\mu_0+\mu_1+\mu_2),\qquad
 W=\sum_{k=0}^3|\mu_k|\,|e_k\rangle\langle e_k|.
 \label{eq:rho_sum}
\end{equation}
The absolute values ensure that $W$ is positive semidefinite even when
a trial vector yields a negative $\mu_k$. In that case,
$\operatorname{Tr}W=\sum_k|\mu_k|>1$.

We diagonalize $W=V\operatorname{diag}(w_0,\ldots,w_3)V^\dagger$ and
set every eigenvalue below $10^{-15}$ to zero. The normalized state is given by
\begin{equation}
 \widehat w_j=
 \begin{cases}
 w_j,&w_j\ge 10^{-15},\\
 0,&w_j<10^{-15},
 \end{cases}
 \qquad
 \rho=\frac{V\operatorname{diag}(\widehat w_0,\ldots,\widehat w_3)V^\dagger}
                 {\sum_{j=0}^3\widehat w_j}.
 \label{eq:rho_clean}
\end{equation}
Thus the physical eigenvalues are the normalized, retained weights.
When all $\mu_k$ are nonnegative and the cutoff removes no positive
weight, $\rho=\sum_k\mu_k|e_k\rangle\langle e_k|$ in exact arithmetic.

\subsection{Parametrization of the Bell operator}
\label{ss:parametrizationofbellinequalities}

Alice chooses among $N_A$ dichotomic observables $M^{0,k}$, $k=0,\ldots,N_A-1$, and Bob among $N_B$ observables $M^{1,l}$, $l=0,\ldots,N_B-1$. Because we optimize the state and the measurements jointly, we can choose Alice's local reference frame so that $M^{0,0}=\sigma_z$. Each remaining observable corresponds to a projective measurement with rank-one projectors, has two angles $\vartheta,\varphi\in[0,2\pi)$, and takes the form
\begin{equation}
 O(\vartheta,\varphi)=
 \begin{pmatrix}
 \cos\vartheta & e^{-i\varphi}\sin\vartheta\\
 e^{i\varphi}\sin\vartheta &-\cos\vartheta
 \end{pmatrix}.
 \label{eq:bell_observable}
\end{equation}
For a given Bell inequality, we construct its operator $\mathcal B$ from
these observables and evaluate $\operatorname{Tr}(\rho\mathcal B)$.
The settings occupy the remaining $2(N_A-1)+2N_B$ entries of $X$.

\subsection{Calculation of the concurrence}
\label{ss:concurrencecalculation}

At each optimization step, we evaluate $C(\rho)$ directly from the first fifteen components of $X$ using \eqref{eq:concurrence_qubit}, avoiding the minimization in \eqref{eq:concurrence}.

For numerical stability, we set $H=(\rho+\rho^\dagger)/2$, $t=\operatorname{Re}\operatorname{Tr}H$, and $\rho_{\mathrm n}=H/t$, returning zero for nonfinite entries of $\rho$ or $t\leq10^{-12}$. Since the eigenvalues $r_j$ of $\rho_{\mathrm n}\widetilde{\rho}_{\mathrm n}$ are theoretically real and nonnegative, we suppress roundoff errors by sorting $\sqrt{\max\{0,\operatorname{Re}r_j\}}$ in descending order to obtain $\lambda_j$ and restricting $C(\rho)$ to $[0,1]$.

Concurrence requires no additional measurement angles. With $M^{0,0}=\sigma_z$ fixed, the search space has dimension $N_D = 15 + 2(N_A-1) + 2N_B = 13 + 2(N_A+N_B)$.

\section{Results}
To determine the numerical estimates of the minimum concurrence compatible with a given Bell value, we optimize at a fixed Bell value $|\mathfrak{B}|_p=p|\mathfrak{B}|_{\mathcal{Q}}$, where $p\in(0,1]$ denotes the fraction of the quantum bound~\cite{cirelson_quantum_1980} and is compatible with the Werner noise \cite{Werner1989}. For CHSH, $p=1/\sqrt{2}$ corresponds to the local bound, $|\mathfrak{B}_{CHSH}|_{p=1/\sqrt{2}}= 2\sqrt{2}/\sqrt{2}=2=|\mathfrak{B}_{CHSH}|_{\mathcal{L}}$.

An exact nonlinear equality constraint restricts the feasible set to a region of measure zero, potentially hindering convergence in derivative-free trust-region methods. Following standard constrained optimization techniques~\cite{NocedalWright2006,Powell1994,cobyqa}, we impose the two-sided constraint
\begin{equation}
    |\mathfrak{B}|_p-\epsilon
    \leqslant \widetilde{|\mathfrak{B}|}
    \leqslant |\mathfrak{B}|_p+\epsilon,
    \label{eq:bell_constraint}
\end{equation}
where $\epsilon=10^{-3}$ defines the absolute deviation tolerance, corresponding to a relative deviation below $0.1\%$ for target Bell values greater than unity.

We employ the derivative-free COBYQA algorithm~\cite{cobyqa}, which strictly respects the prescribed variable bounds, making it suitable for objective functions undefined outside their domain. To mitigate convergence to local minima, we incorporate COBYQA into a basin-hopping procedure~\cite{Wales_1997}.

Since basin-hopping perturbations may violate the prescribed bounds and the normalization condition $\sum_k\mu_k=1$, we implement an acceptance test rejecting invalid solutions after each local minimization. Additionally, we construct the density matrix using $|\mu_k|$, discard eigenvalues below $10^{-15}$, and normalize the resulting matrix to unit trace, ensuring positivity and normalization throughout the optimization.

We present the results of the nonlinear optimization of concurrence and quantum discord for three groups of Bell expressions. The first comprises the CHSH inequality~\cite{CHSH1969} and its modified variant~\cite{Mironowicz_2013},
\begin{equation}
\label{eq:modchsh}
\begin{split}
    \mathfrak{B}_{Mod} &= \langle E(1,2) \rangle + \langle E(1,3) \rangle
    + \langle E(2,1) \rangle \\
    &\quad + \langle E(2,2) \rangle - \langle E(2,3) \rangle.
\end{split}
\end{equation}
The corresponding quantum bounds~\cite{cirelson_quantum_1980} are $|\mathfrak{B}_{CHSH}|_{\mathcal{Q}}=2\sqrt{2}$ and $|\mathfrak{B}_{Mod}|_{\mathcal{Q}}=1+2\sqrt{2}$, respectively, with the local bound of the modified variant given by $|\mathfrak{B}_{Mod}|_{\mathcal{L}}=3$.

The second group includes $BC_3$ and $BC_5$, belonging to the Braunstein--Caves family~\cite{PhysRevLett.61.662}, parametrized by the number $n\geqslant 2$ of binary measurement settings per party,
\begin{equation}
\label{eq:bcn}
\begin{split}
    \mathfrak{B}_{BC_n} &=
    \sum_{i=1}^{n-1}\left(\langle E(i,i)\rangle
    +\langle E(i,i+1)\rangle\right)\\
    &\quad+\langle E(n,n)\rangle-\langle E(n,1)\rangle.
\end{split}
\end{equation}
The quantum and local bounds are $|\mathfrak{B}_{BC_n}|_{\mathcal{Q}}=2n\cos\left(\frac{\pi}{2n}\right)$ and $|\mathfrak{B}_{BC_n}|_{\mathcal{L}}=2n-2$, respectively.

The third group consists of $I_1$ and $I_2$~\cite{Mironowicz_2013}, defined as
\begin{equation}
\label{eq:I1}
\begin{split}
    \mathfrak{B}_{I_1} &= \langle E(1,2) \rangle - \langle E(1,3) \rangle
    - \langle E(2,1) \rangle \\
    &\quad - \langle E(2,2) \rangle + \langle E(3,1) \rangle
    + \langle E(3,3) \rangle \\
    &\quad + \langle E(4,1) \rangle,
\end{split}
\end{equation}
and
\begin{equation}
\label{eq:I2}
\begin{split}
    \mathfrak{B}_{I_2} &= -\langle E(1,2) \rangle + \langle E(1,3) \rangle
    + \langle E(2,1) \rangle \\
    &\quad + \langle E(2,2) \rangle + \langle E(2,3) \rangle
    + \langle E(3,2) \rangle \\
    &\quad - \langle E(3,3) \rangle + \langle E(4,1) \rangle
    + \langle E(4,2) \rangle \\
    &\quad + \langle E(4,3) \rangle.
\end{split}
\end{equation}
Their respective quantum bounds are $|\mathfrak{B}_{I_1}|_{\mathcal{Q}}=1+6\cos\left(\frac{\pi}{6}\right)$ and $|\mathfrak{B}_{I_2}|_{\mathcal{Q}}=2+4\sqrt{2}$, while the local bounds are $|\mathfrak{B}_{I_1}|_{\mathcal{L}}=5$ and $|\mathfrak{B}_{I_2}|_{\mathcal{L}}=6$.

All relations, which were obtained in the process of numerical optimization, display a characteristic concave-down, square-root-like behavior: they show diminishing increases in concurrence as $p$ increases.

\begin{figure}[htbp]
    \centering
	\includegraphics[width=\linewidth]{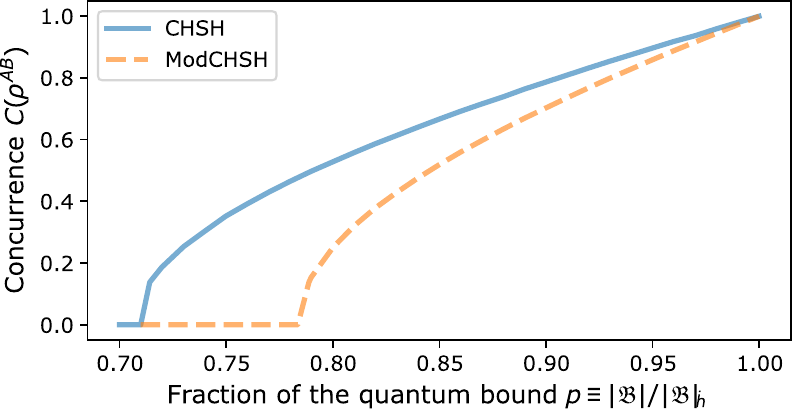}
    \caption{Numerical estimates of the minimum concurrence  $C(\rho^{AB})$ compatible with a given Bell value for the CHSH and ModCHSH Bell equations as a function of the quantum bound fraction $p \equiv |\mathfrak{B}| / |\mathfrak{B}|_{\mathcal{Q}}$.}
	\label{fig:CHSH_concur}
\end{figure}

Figure~\ref{fig:CHSH_concur} presents the numerical estimates of the minimum concurrence compatible with a given Bell value for CHSH and \eqref{eq:modchsh}. The minimum concurrence vanishes at the respective local bounds, $|\mathfrak{B}_{\mathrm{CHSH}}|_{\mathcal{L}}=2$ and $|\mathfrak{B}_{\mathrm{Mod}}|_{\mathcal{L}}=3$, as observed for all other Bell expressions considered. At the quantum bound, both inequalities require maximal entanglement, $C(\rho^{AB})=1.000$. For every fixed $p\in(p_{\mathcal{L}}^{\mathrm{Mod}},1)$, the minimum concurrence for ModCHSH is lower than that for CHSH. For example, at $p=0.85$, $C_{\mathrm{CHSH}}\approx 0.67$ and $C_{\mathrm{Mod}}\approx 0.52$, whereas at $p=0.90$, $C_{\mathrm{CHSH}}\approx 0.79$ and $C_{\mathrm{Mod}}\approx 0.70$.

To quantify the structural similarity between the two concurrence profiles, we adopt a normalized violation parameter presented in~\cite{Okula2026},
\begin{equation}
\label{eq:normalizedviolationparameter}
    \nu(|\mathfrak{B}|) \equiv
    \frac{|\mathfrak{B}|-|\mathfrak{B}|_{\mathcal{L}}}
    {|\mathfrak{B}|_{\mathcal{Q}}-|\mathfrak{B}|_{\mathcal{L}}}
    = \frac{p-p_{\mathcal{L}}}{1-p_{\mathcal{L}}}
    \in [0,1],
\end{equation}
where $p_{\mathcal{L}}$ denotes the classical threshold fraction. This maps the non-classical domain of each Bell inequality onto a common scale, which allows a direct comparison of different concurrence profiles.

\begin{figure}[htbp]
    \centering
	\includegraphics[width=\linewidth]{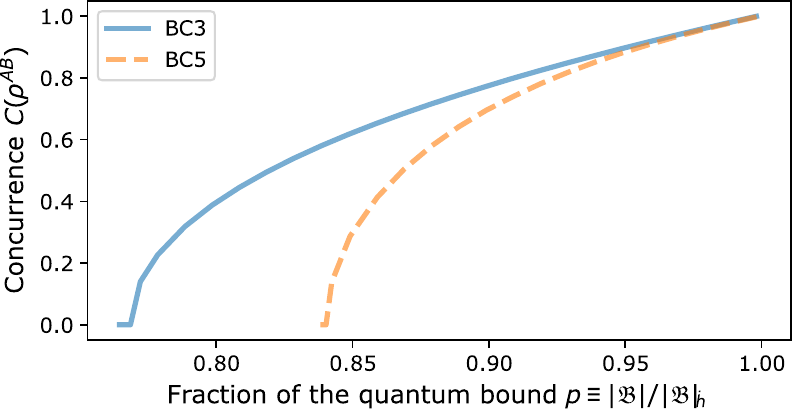}
    \caption{Numerical estimates of the minimum concurrence $C(\rho^{AB})$ compatible with a given Bell value for the Braunstein-Caves chained Bell inequalities $BC_3$ and $BC_5$ \eqref{eq:bcn} as a function of the quantum bound fraction $p \equiv |\mathfrak{B}| / |\mathfrak{B}|_{\mathcal{Q}}$.}
	\label{fig:BC_concur}
\end{figure}

Under this transformation, the minimal concurrence $C_{\mathrm{CHSH}}(\nu)$ and $C_{\mathrm{Mod}}(\nu)$ agree within numerical accuracy across the domain $\nu \in [0,1]$. Both curves display a sharp initial increase followed by a progressively decreasing slope, converging to maximal concurrence at $nu=1$. This suggests that the horizontal shift observed in Figure \ref{fig:CHSH_concur} is primarily governed by the difference in the respective classical thresholds $p_{\mathcal{L}}$, while the underlying dependence of concurrence on the normalized violation remains largely invariant. This behaviour for CHSH and \eqref{eq:modchsh} is consistent with Discord scaling in \cite{Okula2026} for the same Bell equations.

\begin{figure}[htbp]
    \centering
	\includegraphics[width=\linewidth]{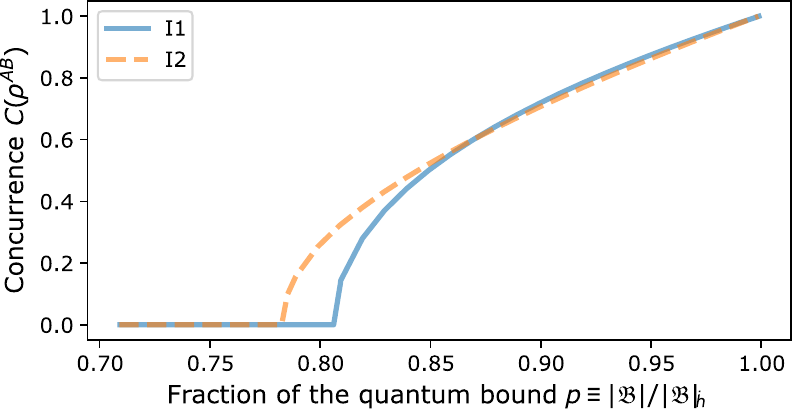}
    \caption{Numerical estimates of the minimum concurrence $C(\rho^{AB})$ compatible with a given Bell value for for the $I_1$ \eqref{eq:I1} and $I_2$ \eqref{eq:I2} chained inequalities as a function of the quantum bound fraction $p \equiv |\mathfrak{B}| / |\mathfrak{B}|_{\mathcal{Q}}$.}
	\label{fig:In_concur}
\end{figure}

For the Braunstein-Caves family of chained Bell expressions, the results of the concurrence optimization are presented in Figure \ref{fig:BC_concur}. Similarly to the case of quantum discord \cite{Okula2026}, it can be noticed that for higher fractions of the quantum bound $p>0.95$, the minimized concurrence values for both expressions are nearly identical. For $p<0.95$, however, the two curves gradually diverge, with $BC_5$ yielding consistently lower concurrence values. The difference becomes particularly pronounced at $p\approx 0.84$, where $BC_5$ achieves its local bound $|\mathfrak{B}_{BC_5}|_{\mathcal{L}}$ and the minimized concurrence vanishes, whereas for $BC_3$ it still amounts to approximately $0.58$. The latter expression achieves its local bound only at $p\approx 0.77$, thus certifying the presence of entanglement for a considerably wider range of fractions of the quantum bound.

\begin{figure}[htbp]
    \centering
	\includegraphics[width=\linewidth]{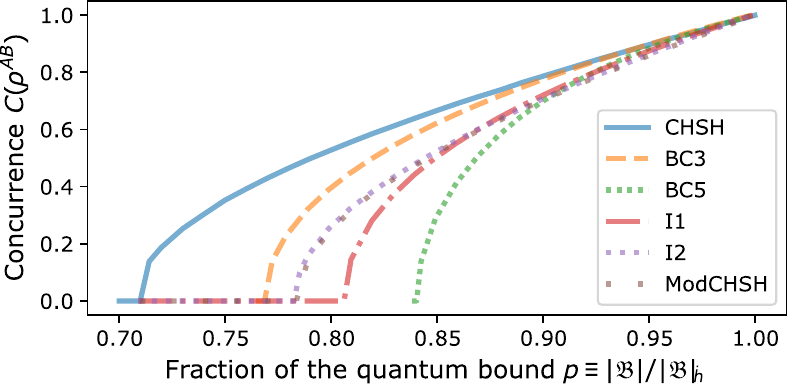}
    \caption{Direct overlay and summary of the minimal quantum concurrence $C(\rho^{AB})$ across all six analyzed Bell expressions as a function of $p \equiv |\mathfrak{B}| / |\mathfrak{B}|_{\mathcal{Q}}$. Standard CHSH forms the upper boundary, requiring the highest quantum correlation resource for a given violation.}
	\label{fig:common}
\end{figure}

For the $I_n$ family of chained Bell expressions, the results of the concurrence optimization are presented in Figure \ref{fig:In_concur}. Similarly to the case of quantum discord \cite{Okula2026}, the minimized concurrence values for $I_1$ and $I_2$ are very close for high fractions of the quantum bound $p>0.87$, with $I_1$ yielding slightly higher values. However, for $p<0.87$, this behavior is reversed, and the difference between the two curves becomes increasingly pronounced as $p$ approaches the local bound of $I_1$. The $I_2$ expression achieves its local bound $|\mathfrak{B}|_\mathcal{L}$ at around $p\approx 0.78$, whereas for $I_1$ this occurs at $p\approx 0.81$. Thus, in the interval $0.78\lesssim p\lesssim 0.81$, the $I_2$ expression certifies the presence of entanglement even for fractions of the quantum bound for which the minimized concurrence of $I_1$ vanishes.

\begin{figure}[!htbp]
    \centering

    \subfloat[$BC_3$ and $BC_5$\label{fig:BC3_vs_BC5}]{%
        \includegraphics[width=\linewidth]{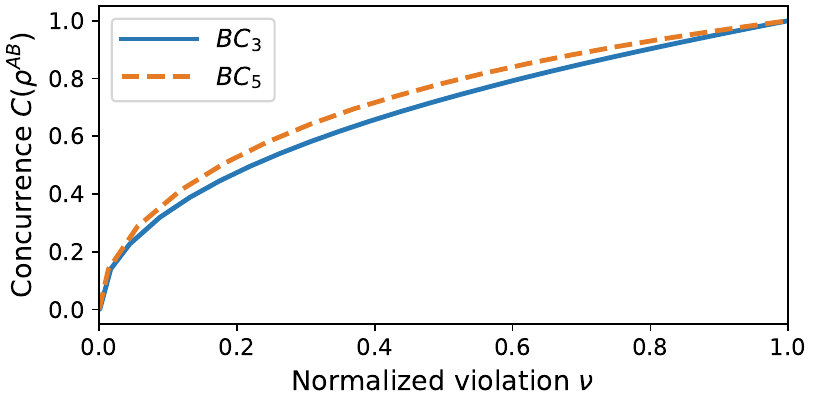}%
    }

    \par\medskip

    \subfloat[$I_1$ and $I_2$\label{fig:I1_vs_I2}]{%
        \includegraphics[width=\linewidth]{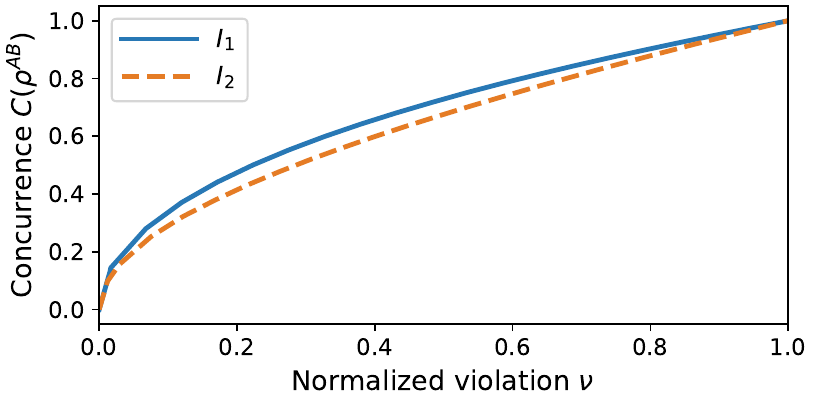}%
    }

    \caption{Minimized concurrence as a function of the normalized
    violation parameter \eqref{eq:normalizedviolationparameter}
    for the Bell expressions (a) $BC_3$ and $BC_5$ and
    (b) $I_1$ and $I_2$.}
    \label{fig:concurrence_comparison}
\end{figure}

Utilizing the normalized violation parameter \eqref{eq:normalizedviolationparameter}, the concurrence profiles within both families exhibit a considerable degree of structural similarity. For the same normalized violation $\nu$, $BC_5$ yields higher minimized concurrence values than $BC_3$, whereas $I_1$ yields higher values than $I_2$. In both cases, the maximum difference amounts to approximately $0.06$ and diminishes as the quantum bound is approached. We present the comparison for the normalized violation parameter in Figure \ref{fig:concurrence_comparison} for both $BC_3$ and $BC_5$, as well as for $I_1$ and $I_2$.

Among the six Bell expressions analyzed in Figure~\ref{fig:common}, the highest numerical estimate of the minimum concurrence compatible with a given Bell value is shown for CHSH, followed by $BC_3$. The advantage of CHSH over the remaining Bell expressions is particularly pronounced in the presence of higher levels of noise. Interestingly, almost identical values of concurrence are certified by $I_2$ and \eqref{eq:modchsh}, despite the latter requiring two fewer measurement settings for Alice and the same number for Bob. Within the $I_n$ family, $I_2$ allows for the certification of higher values of concurrence in the presence of noise, whereas $BC_5$ generally yields the lowest estimated bound among all the expressions considered. As the noise decreases, the differences between the values of concurrence become less pronounced.

\section{Conclusions}  \label{sec:conclusions}
In this work, we numerically estimated the minimum concurrence compatible with a given violation of each of six Bell inequalities. For each prescribed Bell value, we jointly optimized the two-qubit state and the local projective measurements. For all six inequalities, the estimated minimum concurrence vanishes at the local bound, increases most rapidly just above it, and approaches unity at the quantum bound. At a fixed fraction of the quantum bound, the CHSH inequality yields the largest estimated minimum concurrence, while modified CHSH and \(I_2\) yield nearly identical estimates. For the Braunstein–Caves inequalities, increasing the number of measurement settings per party from three to five generally lowers the estimated minimum concurrence. This ordering is reversed when the violation is rescaled from zero at the local bound to unity at the quantum bound. Under this normalization, the concurrence curves for CHSH and modified CHSH nearly coincide.

\section{Acknowledgements}
We acknowledge the use of a computational server financed by the Foundation for Polish Science (IRAP project, ICTQT, contract no. 2018/MAB/5/AS-1, co-financed by the EU within the Smart Growth Operational Programme). Nonlinear optimization was achieved using SciPy \cite{2020SciPy-NMeth}, using COBYQA as the optimization solver \cite{rago_thesis,cobyqa}. PM is supported by the Foundation for Polish Science under IRA Programme, project no. FENG.02.01-IP.05-0006/23, financed by the FENG program 2021-2027, Priority FENG.02, Measure FENG.02.01.

ChatGPT was used to partially modify and optimise supporting code for numerical experiments, after an initial code used for preliminary results was fed to the model. Furthermore, it was used for language checking and text formatting (together with Grammarly). All calculations and code were manually verified and tested by the author. The author reviewed and edited the final text himself and takes full responsibility for the work.

\bibliographystyle{unsrtnat}
\bibliography{references}

@article{Horodecki2009,
  author        = {Horodecki, Ryszard and Horodecki, Pawe{\l} and Horodecki, Micha{\l} and
                   Horodecki, Karol},
  title         = {Quantum entanglement},
  journal       = {Reviews of Modern Physics},
  volume        = {81},
  number        = {2},
  pages         = {865--942},
  year          = {2009},
  month         = jun,
  date          = {2009-06-17},
  doi           = {10.1103/RevModPhys.81.865},
  eprint        = {quant-ph/0702225},
  archivePrefix = {arXiv}
}

@article{Vidal2002,
  author        = {Vidal, G. and Werner, R. F.},
  title         = {Computable measure of entanglement},
  journal       = {Physical Review A},
  volume        = {65},
  number        = {3},
  pages         = {032314},
  year          = {2002},
  month         = feb,
  date          = {2002-02-22},
  doi           = {10.1103/PhysRevA.65.032314}
}

@article{Ollivier2001,
  author        = {Ollivier, Harold and Zurek, Wojciech H.},
  title         = {Quantum Discord: A Measure of the Quantumness of Correlations},
  journal       = {Physical Review Letters},
  volume        = {88},
  number        = {1},
  pages         = {017901},
  year          = {2001},
  month         = dec,
  date          = {2001-12-14},
  doi           = {10.1103/PhysRevLett.88.017901}
}

@article{Werner1989,
  author        = {Werner, Reinhard F.},
  title         = {Quantum states with {Einstein-Podolsky-Rosen} correlations admitting a
                   hidden-variable model},
  journal       = {Physical Review A},
  volume        = {40},
  number        = {8},
  pages         = {4277--4281},
  year          = {1989},
  month         = oct,
  date          = {1989-10-01},
  doi           = {10.1103/PhysRevA.40.4277}
}

@article{Hill1997,
  author        = {Hill, Scott and Wootters, William K.},
  title         = {Entanglement of a Pair of Quantum Bits},
  journal       = {Physical Review Letters},
  volume        = {78},
  number        = {26},
  pages         = {5022--5025},
  year          = {1997},
  month         = jun,
  date          = {1997-06-30},
  doi           = {10.1103/PhysRevLett.78.5022},
  eprint        = {quant-ph/9703041},
  archivePrefix = {arXiv}
}

@article{Wootters1998,
  author        = {Wootters, William K.},
  title         = {Entanglement of Formation of an Arbitrary State of Two Qubits},
  journal       = {Physical Review Letters},
  volume        = {80},
  number        = {10},
  pages         = {2245--2248},
  year          = {1998},
  month         = mar,
  date          = {1998-03-09},
  doi           = {10.1103/PhysRevLett.80.2245},
  eprint        = {quant-ph/9709029},
  archivePrefix = {arXiv}
}

@article{Hildebrand2007,
  author        = {Hildebrand, Roland},
  title         = {Concurrence revisited},
  journal       = {Journal of Mathematical Physics},
  volume        = {48},
  number        = {10},
  pages         = {102108},
  year          = {2007},
  month         = oct,
  date          = {2007-10},
  doi           = {10.1063/1.2795840}
}

@misc{Fulop2023,
  author        = {F{\"u}l{\"o}p, A.},
  title         = {Quantum entanglement approaching with concurrence in the presence of chaos},
  year          = {2023},
  month         = dec,
  date          = {2023-12-28},
  eprint        = {2312.17280},
  archivePrefix = {arXiv},
  primaryClass  = {quant-ph},
  url           = {https://arxiv.org/abs/2312.17280}
}

@misc{FriasPerez2026,
  author        = {Fr{\'i}as P{\'e}rez, Miguel and Ac{\'i}n, Antonio},
  title         = {Local Certification of Many-Body Steady States},
  year          = {2026},
  month         = feb,
  date          = {2026-02-06},
  eprint        = {2602.06487},
  archivePrefix = {arXiv},
  primaryClass  = {quant-ph},
  url           = {https://arxiv.org/abs/2602.06487}
}

@article{Moroder2013,
  author        = {Moroder, Tobias and Bancal, Jean-Daniel and Liang, Yeong-Cherng and Hofmann,
                   Martin and G{\"u}hne, Otfried},
  title         = {Device-Independent Entanglement Quantification and Related Applications},
  journal       = {Physical Review Letters},
  volume        = {111},
  number        = {3},
  pages         = {030501},
  year          = {2013},
  month         = jul,
  date          = {2013-07-15},
  doi           = {10.1103/PhysRevLett.111.030501}
}

@article{Liang2011,
  author        = {Liang, Yeong-Cherng and V{\'e}rtesi, Tam{\'a}s and Brunner, Nicolas},
  title         = {Semi-device-independent bounds on entanglement},
  journal       = {Physical Review A},
  volume        = {83},
  number        = {2},
  pages         = {022108},
  year          = {2011},
  month         = feb,
  date          = {2011-02-24},
  doi           = {10.1103/PhysRevA.83.022108}
}

@article{CHSH1969,
  author        = {Clauser, John F. and Horne, Michael A. and Shimony, Abner and Holt, Richard
                   A.},
  title         = {Proposed Experiment to Test Local Hidden-Variable Theories},
  journal       = {Physical Review Letters},
  volume        = {23},
  number        = {15},
  pages         = {880--884},
  year          = {1969},
  month         = oct,
  date          = {1969-10-13},
  doi           = {10.1103/PhysRevLett.23.880}
}

@article{Verstraete2002,
  author        = {Verstraete, Frank and Wolf, Michael M.},
  title         = {Entanglement versus {Bell} Violations and Their Behavior under Local
                   Filtering Operations},
  journal       = {Physical Review Letters},
  volume        = {89},
  number        = {17},
  pages         = {170401},
  year          = {2002},
  month         = oct,
  date          = {2002-10-02},
  doi           = {10.1103/PhysRevLett.89.170401}
}

@article{Zhu2024,
  author        = {Zhu, Yuwei and Zhang, Xingjian and Ma, Xiongfeng},
  title         = {Interplay among entanglement, measurement incompatibility, and nonlocality},
  journal       = {Quantum Science and Technology},
  volume        = {9},
  number        = {4},
  pages         = {045008},
  year          = {2024},
  month         = jul,
  date          = {2024-07-10},
  doi           = {10.1088/2058-9565/ad5aba}
}

@misc{Okula2026,
  author        = {Oku{\l}a, Robert and Misiak, Adrian and Mironowicz, Piotr},
  title         = {Mapping correlations between quantum discord and {Bell} non-locality},
  year          = {2026},
  month         = may,
  date          = {2026-05-04},
  eprint        = {2605.03194},
  archivePrefix = {arXiv},
  primaryClass  = {quant-ph},
  url           = {https://arxiv.org/abs/2605.03194}
}

@article{Arnesen2001,
  author        = {Arnesen, M. C. and Bose, S. and Vedral, V.},
  title         = {Natural Thermal and Magnetic Entanglement in the {1D} {Heisenberg} Model},
  journal       = {Physical Review Letters},
  volume        = {87},
  number        = {1},
  pages         = {017901},
  year          = {2001},
  month         = jun,
  date          = {2001-06-14},
  doi           = {10.1103/PhysRevLett.87.017901}
}

@article{cirelson_quantum_1980,
  author        = {Cirel'son, B. S.},
  title         = {Quantum generalizations of {Bell}'s inequality},
  journal       = {Letters in Mathematical Physics},
  volume        = {4},
  number        = {2},
  pages         = {93--100},
  year          = {1980},
  month         = mar,
  date          = {1980-03},
  doi           = {10.1007/BF00417500}
}

@article{PhysRevLett.61.662,
  author        = {Braunstein, Samuel L. and Caves, Carlton M.},
  title         = {Information-Theoretic {Bell} Inequalities},
  journal       = {Physical Review Letters},
  volume        = {61},
  number        = {6},
  pages         = {662--665},
  year          = {1988},
  month         = aug,
  date          = {1988-08-08},
  doi           = {10.1103/PhysRevLett.61.662}
}

@article{PhysRevA.87.020302,
  author        = {Li, Hong-Wei and Mironowicz, Piotr and Paw{\l}owski, Marcin and Yin,
                   Zhen-Qiang and Wu, Yu-Chun and Wang, Shuang and Chen, Wei and Hu, Hong-Gang
                   and Guo, Guang-Can and Han, Zheng-Fu},
  title         = {Relationship between semi- and fully-device-independent protocols},
  journal       = {Physical Review A},
  volume        = {87},
  number        = {2},
  pages         = {020302},
  year          = {2013},
  month         = feb,
  date          = {2013-02-14},
  doi           = {10.1103/PhysRevA.87.020302}
}

@article{Gisin_1998,
  author        = {Gisin, Nicolas and Bechmann-Pasquinucci, Helle},
  title         = {{Bell} inequality, {Bell} states and maximally entangled states for {$n$}
                   qubits},
  journal       = {Physics Letters A},
  volume        = {246},
  number        = {1--2},
  pages         = {1--6},
  year          = {1998},
  month         = sep,
  date          = {1998-09-07},
  doi           = {10.1016/S0375-9601(98)00516-7}
}

@article{Seevinck_2002,
  author        = {Seevinck, Michael and Svetlichny, George},
  title         = {{Bell}-Type Inequalities for Partial Separability in {$N$}-Particle Systems
                   and Quantum Mechanical Violations},
  journal       = {Physical Review Letters},
  volume        = {89},
  number        = {6},
  pages         = {060401},
  year          = {2002},
  month         = jul,
  date          = {2002-07-18},
  doi           = {10.1103/PhysRevLett.89.060401}
}

@article{PhysRevLett.88.230406,
  author        = {Uffink, Jos},
  title         = {Quadratic {Bell} Inequalities as Tests for Multipartite Entanglement},
  journal       = {Physical Review Letters},
  volume        = {88},
  number        = {23},
  pages         = {230406},
  year          = {2002},
  month         = may,
  date          = {2002-05-23},
  doi           = {10.1103/PhysRevLett.88.230406}
}

@article{Designolle_2023,
  author        = {Designolle, S{\'e}bastien and Iommazzo, Gabriele and Besan{\c{c}}on, Mathieu
                   and Knebel, Sebastian and Gel{\ss}, Patrick and Pokutta, Sebastian},
  title         = {Improved local models and new {Bell} inequalities via {Frank-Wolfe}
                   algorithms},
  journal       = {Physical Review Research},
  volume        = {5},
  number        = {4},
  pages         = {043059},
  year          = {2023},
  month         = oct,
  date          = {2023-10-18},
  doi           = {10.1103/PhysRevResearch.5.043059}
}

@article{Mironowicz_2013,
  author        = {Mironowicz, Piotr and Paw{\l}owski, Marcin},
  title         = {Robustness of quantum-randomness expansion protocols in the presence of
                   noise},
  journal       = {Physical Review A},
  volume        = {88},
  number        = {3},
  pages         = {032319},
  year          = {2013},
  month         = sep,
  date          = {2013-09-18},
  doi           = {10.1103/PhysRevA.88.032319}
}

@article{Wales_1997,
  author        = {Wales, David J. and Doye, Jonathan P. K.},
  title         = {Global Optimization by Basin-Hopping and the Lowest Energy Structures of
                   {Lennard-Jones} Clusters Containing up to 110 Atoms},
  journal       = {The Journal of Physical Chemistry A},
  volume        = {101},
  number        = {28},
  pages         = {5111--5116},
  year          = {1997},
  month         = jul,
  date          = {1997-07-10},
  doi           = {10.1021/jp970984n}
}

@book{NocedalWright2006,
  author        = {Nocedal, Jorge and Wright, Stephen J.},
  title         = {Numerical Optimization},
  series        = {Springer Series in Operations Research and Financial Engineering},
  edition       = {Second},
  publisher     = {Springer},
  address       = {New York, NY},
  year          = {2006},
  month         = jul,
  date          = {2006-07-27},
  doi           = {10.1007/978-0-387-40065-5}
}

@incollection{Powell1994,
  author        = {Powell, M. J. D.},
  title         = {A Direct Search Optimization Method That Models the Objective and Constraint
                   Functions by Linear Interpolation},
  editor        = {Gomez, Susana and Hennart, Jean-Pierre},
  booktitle     = {Advances in Optimization and Numerical Analysis},
  series        = {Mathematics and Its Applications},
  volume        = {275},
  pages         = {51--67},
  publisher     = {Springer},
  address       = {Dordrecht},
  year          = {1994},
  month         = apr,
  date          = {1994-04-30},
  doi           = {10.1007/978-94-015-8330-5_4}
}

@phdthesis{rago_thesis,
  author        = {Ragonneau, Tom M.},
  title         = {Model-Based Derivative-Free Optimization Methods and Software},
  school        = {Department of Applied Mathematics, The Hong Kong Polytechnic University},
  address       = {Hong Kong, China},
  year          = {2022},
  month         = aug,
  date          = {2022-08},
  doi           = {10.48550/arXiv.2210.12018},
  eprint        = {2210.12018},
  archivePrefix = {arXiv},
  primaryClass  = {math.OC},
  url           = {https://theses.lib.polyu.edu.hk/handle/200/12294}
}

@misc{cobyqa,
  author        = {Ragonneau, Tom M. and Zhang, Zaikun},
  title         = {{COBYQA} {Version} 1.1.2},
  howpublished  = {Computer software},
  year          = {2024},
  month         = sep,
  date          = {2024-09-03},
  url           = {https://www.cobyqa.com/v1.1.2/}
}

@article{2020SciPy-NMeth,
  author        = {Virtanen, Pauli and Gommers, Ralf and Oliphant, Travis E. and Haberland,
                   Matt and Reddy, Tyler and Cournapeau, David and Burovski, Evgeni and
                   Peterson, Pearu and Weckesser, Warren and Bright, Jonathan and {van der
                   Walt}, St{\'e}fan J. and Brett, Matthew and Wilson, Joshua and Millman, K.
                   Jarrod and Mayorov, Nikolay and Nelson, Andrew R. J. and Jones, Eric and
                   Kern, Robert and Larson, Eric and Carey, C J and Polat, {\.I}lhan and Feng,
                   Yu and Moore, Eric W. and {VanderPlas}, Jake and Laxalde, Denis and
                   Perktold, Josef and Cimrman, Robert and Henriksen, Ian and Quintero, E. A.
                   and Harris, Charles R. and Archibald, Anne M. and Ribeiro, Ant{\^o}nio H.
                   and Pedregosa, Fabian and {van Mulbregt}, Paul and {SciPy 1.0 Contributors}},
  title         = {{SciPy} 1.0: fundamental algorithms for scientific computing in {Python}},
  journal       = {Nature Methods},
  volume        = {17},
  number        = {3},
  pages         = {261--272},
  year          = {2020},
  month         = feb,
  date          = {2020-02-03},
  doi           = {10.1038/s41592-019-0686-2}
}

@article{Uhlmann2000,
  author        = {Uhlmann, Armin},
  title         = {Fidelity and concurrence of conjugated states},
  journal       = {Physical Review A},
  volume        = {62},
  number        = {3},
  pages         = {032307},
  year          = {2000},
  month         = aug,
  date          = {2000-08-16},
  doi           = {10.1103/PhysRevA.62.032307}
}

@article{Rungta2003,
  author        = {Rungta, Pranaw and Caves, Carlton M.},
  title         = {Concurrence-based entanglement measures for isotropic states},
  journal       = {Physical Review A},
  volume        = {67},
  number        = {1},
  pages         = {012307},
  year          = {2003},
  month         = jan,
  date          = {2003-01-14},
  doi           = {10.1103/PhysRevA.67.012307}
}

@article{kong2022mixedstateparametrizationtwoqubit,
  author        = {Kong, Otto C. W. and Ting, Hock King},
  title         = {Mixed-state parameterization and two-qubit entanglement},
  journal       = {Quantum Information Processing},
  volume        = {21},
  number        = {7},
  pages         = {241},
  year          = {2022},
  month         = jul,
  date          = {2022-07-11},
  doi           = {10.1007/s11128-022-03589-4},
  eprint        = {2112.10011},
  archivePrefix = {arXiv},
  primaryClass  = {quant-ph}
}

@article{PhysRevA.96.012113,
  author        = {Divi{\'a}nszky, P{\'e}ter and Bene, Erika and V{\'e}rtesi, Tam{\'a}s},
  title         = {Qutrit witness from the {Grothendieck} constant of order four},
  journal       = {Physical Review A},
  volume        = {96},
  number        = {1},
  pages         = {012113},
  year          = {2017},
  month         = jul,
  date          = {2017-07-13},
  doi           = {10.1103/PhysRevA.96.012113}
}

@misc{brierley2017convexseparationconvexoptimization,
  author        = {Brierley, Stephen and Navascu{\'e}s, Miguel and V{\'e}rtesi, Tam{\'a}s},
  title         = {Convex separation from convex optimization for large-scale problems},
  year          = {2016},
  month         = sep,
  date          = {2016-09-16},
  eprint        = {1609.05011},
  archivePrefix = {arXiv},
  primaryClass  = {quant-ph},
  url           = {https://arxiv.org/abs/1609.05011}
}

@article{PhysRevA.78.032112,
  author        = {V{\'e}rtesi, Tam{\'a}s},
  title         = {More efficient {Bell} inequalities for {Werner} states},
  journal       = {Physical Review A},
  volume        = {78},
  number        = {3},
  pages         = {032112},
  year          = {2008},
  month         = sep,
  date          = {2008-09-17},
  doi           = {10.1103/PhysRevA.78.032112}
}

@article{PhysRevLett.129.150403,
  author        = {Wooltorton, Lewis and Brown, Peter and Colbeck, Roger},
  title         = {Tight Analytic Bound on the Trade-Off between Device-Independent Randomness
                   and Nonlocality},
  journal       = {Physical Review Letters},
  volume        = {129},
  number        = {15},
  pages         = {150403},
  year          = {2022},
  month         = oct,
  date          = {2022-10-05},
  doi           = {10.1103/PhysRevLett.129.150403}
}

@article{Brunner2014,
  author        = {Brunner, Nicolas and Cavalcanti, Daniel and Pironio, Stefano and Scarani,
                   Valerio and Wehner, Stephanie},
  title         = {{Bell} nonlocality},
  journal       = {Reviews of Modern Physics},
  volume        = {86},
  number        = {2},
  pages         = {419--478},
  year          = {2014},
  month         = apr,
  date          = {2014-04-18},
  doi           = {10.1103/RevModPhys.86.419}
}

@article{Osterloh2002,
  author        = {Osterloh, A. and Amico, L. and Falci, G. and Fazio, R.},
  title         = {Scaling of entanglement close to a quantum phase transition},
  journal       = {Nature},
  volume        = {416},
  number        = {6881},
  pages         = {608--610},
  year          = {2002},
  month         = apr,
  date          = {2002-04-11},
  doi           = {10.1038/416608a}
}

@article{Yu2004,
  author        = {Yu, Ting and Eberly, J. H.},
  title         = {Finite-Time Disentanglement via Spontaneous Emission},
  journal       = {Physical Review Letters},
  volume        = {93},
  number        = {14},
  pages         = {140404},
  year          = {2004},
  month         = sep,
  date          = {2004-09-29},
  doi           = {10.1103/PhysRevLett.93.140404}
}

@article{Bose2003,
  author        = {Bose, Sougato},
  title         = {Quantum Communication through an Unmodulated Spin Chain},
  journal       = {Physical Review Letters},
  volume        = {91},
  number        = {20},
  pages         = {207901},
  year          = {2003},
  month         = nov,
  date          = {2003-11-10},
  doi           = {10.1103/PhysRevLett.91.207901}
}

@article{Coffman2000,
  author        = {Coffman, Valerie and Kundu, Joydip and Wootters, William K.},
  title         = {Distributed entanglement},
  journal       = {Physical Review A},
  volume        = {61},
  number        = {5},
  pages         = {052306},
  year          = {2000},
  month         = apr,
  date          = {2000-04-10},
  doi           = {10.1103/PhysRevA.61.052306}
}

@article{Walborn2006,
  author        = {Walborn, S. P. and Souto Ribeiro, P. H. and Davidovich, L. and Mintert, F.
                   and Buchleitner, A.},
  title         = {Experimental determination of entanglement with a single measurement},
  journal       = {Nature},
  volume        = {440},
  number        = {7087},
  pages         = {1022--1024},
  year          = {2006},
  month         = apr,
  date          = {2006-04-20},
  doi           = {10.1038/nature04627}
}

\end{document}